# Random-Split Accuracy versus Real Generalization: A Reproducibility Study of Machine Learning Models for Entrained Fraction Prediction

Pablo Guillen-Rondon

Department of Computer Science and Engineering Technology, University of Houston–Downtown, Houston, TX, USA

guillenrondonp@uhd.edu

December 2026

**Abstract**

The entrained droplet fraction $e$, the share of the liquid carried as droplets in the gas core of annular flow, is a key closure for pressure-drop, film-thickness and dry-out predictions. Machine-learning (ML) models for $e$ report high accuracy, but they are usually validated with random train/test splits in which neighboring measurements from the same experimental campaign appear on both sides, a form of leakage that can overstate how well a model will perform in a new facility. We examine this issue by reproducing, from its public supplementary data, the 8-6-1 artificial neural network (ANN) of Aliyu et al. (2023), trained on 1367 vertical-flow measurements from 29 studies, and by extending it with modern regressors, campaign-wise validation and uncertainty quantification. The qualitative conclusions of the original study hold: five empirical correlations scatter widely (best $R^2 = 0.06$, RMSE = 0.28) and the ANN is much better. Over ten random 80/10/10 splits the re-implemented 8-6-1 network reaches test $R^2 = 0.878 \pm 0.045$ (RMSE ≈ 0.10), lower than the reported $R^2 = 0.97$; the published network could not be reconstructed because the feature-scaling parameters were not reported. Repeated measurements in the database bound any deterministic model at $R^2 \leq 0.986$. Log-scaled inputs with larger, seed-averaged networks, or a Gaussian process (GP) with per-input length scales, reduce the randomly cross-validated RMSE to 0.060 ($R^2 = 0.956$). However, when whole experimental sources are held out, every model degrades to RMSE 0.27–0.38, no better than the best correlation, and neither physics-hybrid residual learning nor monotonic constraints closes the gap. The GP differs in one useful respect: its nominal 95% predictive intervals still contain 94.9% of the measurements on unseen sources, because they widen to a mean width of 0.992, honest but nearly uninformative, so the model signals when it is extrapolating rather than failing silently. Notebooks, data and a checklist that reproduces every number in this paper are openly available. These results suggest that random train/test validation is insufficient for entrained-fraction modeling and that group-wise validation and uncertainty quantification should become standard practice for machine-learning closures in multiphase flow.

## 1 Introduction

In vertical annular gas–liquid flow the liquid travels as a film on the pipe wall while the gas flows in the core. Gas shear tears droplets from the crests of disturbance waves on the film (atomization), the droplets travel with the gas, and some return to the film (deposition) [1], [2]. The **entrained droplet fraction**

$$e = \frac{\dot{m}_{\mathrm{LE}}}{\dot{m}_L} = 1 - \frac{\dot{m}_{\mathrm{LF}}}{\dot{m}_L}, \qquad 0 \leq e \leq 1 \tag{1}$$

where $\dot{m}_L$, $\dot{m}_{\mathrm{LE}}$ and $\dot{m}_{\mathrm{LF}}$ are the total, entrained and film liquid mass flow rates, controls the density of the droplet-laden core, the film flow rate and thickness, and hence the interfacial friction and pressure gradient. In heated channels the film is depleted by both evaporation and entrainment, so $e$ also controls the onset of dry-out and the critical heat flux. Mechanistic two-fluid and three-field models therefore need $e$ as a closure relation.

Because $e$ cannot be computed from first principles, engineers have relied on empirical correlations fitted to one or a few data sets [3], [4], [5], [6], [7], [8], [9]. A recent critical assessment showed how strongly these correlations and the underlying data disagree [10]. Machine learning (ML) has therefore been proposed as an alternative. Aliyu et al. [11] compiled 1367 vertical-flow points from 29 studies and trained an 8-6-1 ANN with the Levenberg–Marquardt (LM) algorithm, reporting $R^2 = 0.97$ against $R^2 \leq 0.82$ for other regressors. Since then, ML models for $e$ have multiplied: random forests, gradient boosting and deep networks [12], physics-informed residual models that learn the error of a correlation [13], [14], and physics-guided models for three-field thermal-hydraulic codes [15]. A 2026 review of liquid-holdup prediction reaches a similar conclusion for the wider two-phase field: data-driven models are promising but must be combined with physical constraints and validated carefully [16].

Careful validation is exactly where ML-based science is fragile. Leakage between training and test data has inflated reported accuracy across many fields [17], and consensus guidelines now ask authors to report data provenance, splitting strategy and code [18], [19]. Engineering and fluid-dynamics applications are not exempt: a systematic review of ML for fluid-related partial differential equations found that weak baselines and selective reporting lead to widespread over-optimism [20], and community benchmark datasets with fixed splits, such as PDEBench [21], were created precisely so that methods can be compared on equal terms. Two-phase-flow closures have no such benchmark yet; most ML studies compile their own database from published experiments and validate on random splits.

That last point is the central concern of this paper. A database of closure measurements is **grouped**: each experimental campaign contributes a dense set of points, often a smooth curve, measured in one facility, with one fluid pair and one measurement technique. A random split places neighboring points of the same curve in both the training and the test set, so the test score mostly measures interpolation along curves the model has already seen. When data are grouped in this way, random cross-validation overestimates performance on new groups [22], and the question that matters to an engineer (how accurate is the model in a facility that was not in the database?) requires group-wise validation. Because the database is organized by experimental campaign, we evaluate performance on unseen campaigns with leave-one-source-out (LOSO) validation throughout this study, alongside the random splits used in the original work.

This work is not primarily a new predictive model. Rather, it is a reproducibility and generalization study that evaluates whether reported machine-learning performance survives validation on unseen experimental campaigns. We reproduce the study of Aliyu et al. [11] from its public supplementary data and use it as a case study of this issue. Our main finding is that model rankings obtained with random splits do not carry over to unseen experimental sources: the most accurate models under random cross-validation are no better than the best empirical correlation when a whole campaign is held out (Fig. 1). Our contributions are:

1. an open, deterministic Python re-implementation of every step, including MATLAB-style LM training with early stopping;

2. a quantitative check of each claim of the original paper, including the published weights and the internal consistency of the reported metrics;
3. an analysis of the **irreducible noise** in the database, which bounds the accuracy any model can reach;
4. a benchmark of modern regressors under the paper’s protocol and under **leave-one-source-out** validation, plus tests of physics-hybrid and monotonic models;
5. an assessment of the calibration of GP predictive uncertainty under both protocols; and
6. practical guidance on how to reproduce the study, improve the ANN, and use such models in engineering design.

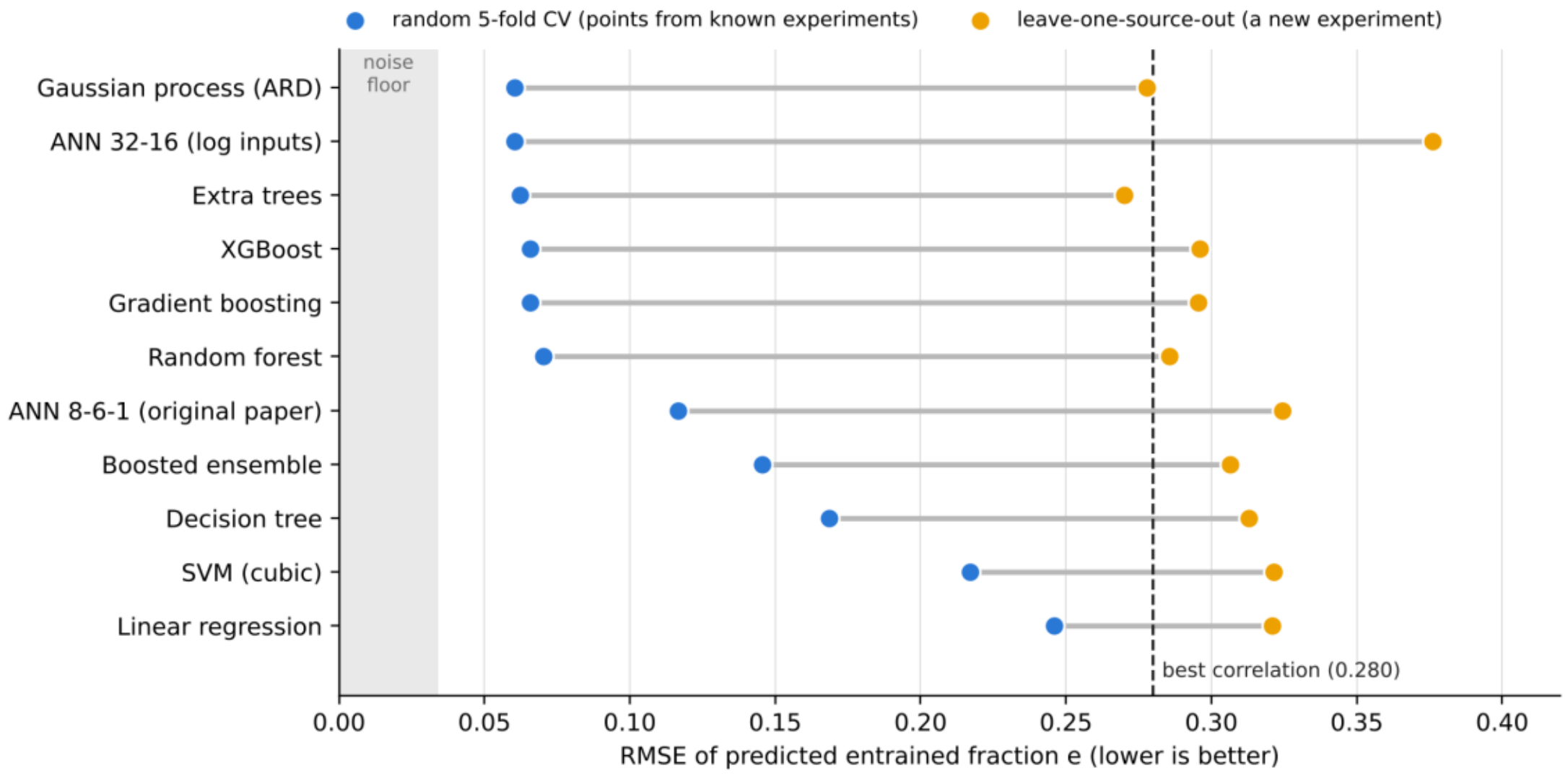

Figure 1. Summary of the main result. For every model, the error under random 5-fold cross-validation (blue; points from experiments seen in training) and under leave-one-source-out validation (yellow; a new experiment). Random splits suggest RMSE ≈ 0.06; on a new experiment every model returns to RMSE 0.27–0.38, the level of the best empirical correlation (dashed). Grey band: replicate-noise floor.

To our knowledge, this is the first study of entrained-fraction prediction to combine independent ANN reproduction, noise-ceiling estimation, leave-one-source-out validation, and predictive uncertainty calibration within a common benchmark.

# 2 Background

## 2.1 Empirical correlations

Table 1 lists the five correlations used by Aliyu et al. [11]. All are power laws in the gas Weber number $\mathrm{We}_G = \rho_G U_{\mathrm{sg}}^2 D/\sigma$ and the liquid (and sometimes gas) Reynolds numbers $\mathrm{Re}_L = \rho_L U_{\mathrm{sl}} D/\mu_L$, $\mathrm{Re}_G = \rho_G U_{\mathrm{sg}} D/\mu_G$, squashed into $[0,1]$ by tanh or by $e/(1-e)$.

Table 1. The five correlations of Aliyu et al. [11], Table 1. $x$: gas mass quality; $\rho_c$: core density; $C_w$ and $N_\mu$: Berna’s viscosity factor and number.

| Reference | Correlation |
| --- | --- |
| Ishii & Mishima (1989) [3] | $e = \tanh\left(7.25 \times 10^{-7} \mathrm{We}^{1.25} \mathrm{Re}_L^{0.25}\right)$, $\mathrm{We} = \mathrm{We}_G (\Delta\rho/\rho_G)^{1/3}$ |
| Cioncolini & Thome (2010) [6] | $e = \left(1 + 13.18\, \mathrm{We}_c^{-0.655}\right)^{-10.77}$, core Weber number from core velocity, density, diameter |
| Cioncolini & Thome (2012) [7] | $e = \left(1 + 279.6\, \mathrm{We}_c^{-0.8395}\right)^{-2.209}$, $\mathrm{We}_c = \rho_c U_{\mathrm{sg}}^2 D/\sigma$ |

| Reference | Correlation |
| --- | --- |
| Berna et al. (2015) [8] | $e/(1-e) = 5.51 \times 10^{-7} \mathrm{We}_G^{2.68} \mathrm{Re}_L^{0.34} \mathrm{Re}_G^{-2.62} (\rho_L/\rho_G)^{0.37} (\mu_L/\mu_G)^{3.71} C_w^{4.24}$ |
| Aliyu et al. (2017) [9] | logistic in $\mathrm{We}^{0.33} \mathrm{Re}_L^{0.27}$ ($U_{\mathrm{sg}} > 40$ m/s) or $\mathrm{We}^{0.15} \mathrm{Re}_G^{0.20} \mathrm{Re}_L^{0.23}$ |

The Cioncolini–Thome correlations require the core density $\rho_c = [x + e(1-x)]/[x/\rho_G + e(1-x)/\rho_L]$, which depends on $e$ itself, so they are solved by fixed-point iteration. The 2010 version also needs a void fraction, which Table 1 of the original paper does not specify; we used the 2012 annular void-fraction model of the same authors.

## 2.2 The 8-6-1 network of Aliyu et al.

The network maps eight-dimensional inputs $\mathbf{x} = (D, U_{\mathrm{sg}}, U_{\mathrm{sl}}, \rho_L, \rho_G, \sigma, \mu_L, \mu_G)$, each scaled to $[-1,1]$ by $\tilde{x} = 2(x - x_{\min})/(x_{\max} - x_{\min}) - 1$, through six tanh neurons to a linear output:

$$e = \sum_{j=1}^{6} w_j \tanh\left( \sum_{i=1}^{8} w_{ij}\, \tilde{x}_i + b_j \right) + b \tag{2}$$

61 parameters in total. It was trained in MATLAB with LM (trainlm) [23] on a random 80/10/10 train/validation/test division, with early stopping after 20 validation failures, initial damping $\mu = 1$, decrease and increase factors 0.8 and 1.5, and at most 5000 epochs. Each LM step solves

$$(\mathbf{J}^\top \mathbf{J} + \mu \mathbf{I})\, \Delta \mathbf{w} = \mathbf{J}^\top \mathbf{r} \tag{3}$$

where $\mathbf{J}$ is the Jacobian of the network outputs with respect to the weights and $\mathbf{r}$ the residual vector. The paper reported $R^2 = 0.9998$ (training), 0.9518 (validation), 0.9941 (test) and 0.97 (all data), with MSE = 0.0019 and RMSE = 0.005.

# 3 Data and methods

## 3.1 Database

We use the supplementary spreadsheet of Aliyu et al. [11]: 1367 rows with the eight inputs and $e$. Pipe diameters range from 5 to 127 mm, $U_{\mathrm{sg}}$ from 1.4 to 116 m/s, $U_{\mathrm{sl}}$ from 0.005 to 11.5 m/s, $\rho_G$ from 1.2 to 88 $kg/m^3$, and $e$ from 0.003 to 0.99 (mean 0.46). A CSV copy circulated with the data agrees with the spreadsheet except for rounding of $\mu_G$ in 75 rows (relative difference < 0.15%).

**Experimental sources.** The file has no source column. Because each campaign used one pipe and one fluid pair, grouping rows by diameter and fluid system (air–water/helium–water, high-pressure steam–water, refrigerants R12/R113, glycerine solutions) recovers 28 groups that match the 29 sources of the paper’s Table 2, for example 170 points at 5 mm, 153 steam–water points at 14 mm and 97 points at 32 mm. About 69% of the points are air–water. These groups define the folds of the leave-one-source-out validation below. About 95% of the points satisfy the Taitel–Bornea–Dukler criterion for annular flow, $U_{\mathrm{sg}} \geq 3.1[\sigma g(\rho_L - \rho_G)]^{1/4}/\rho_G^{1/2}$ [24]; most of the remainder are low-$U_{\mathrm{sg}}$ runs in a 101.6 mm pipe. Following the paper, all points are kept.

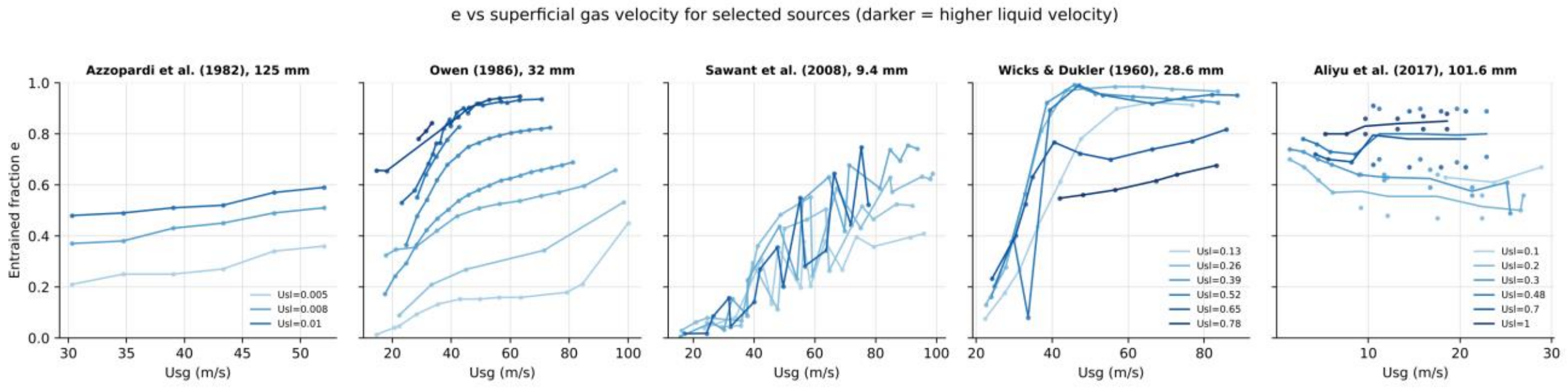

Figure 2. Entrained fraction versus superficial gas velocity for five sources of the database (darker lines: higher $U_{\mathrm{sl}}$), reproducing Fig. 3 of Aliyu et al. Lines join the mean of repeated runs.

Within each source $e$ rises with $U_{\mathrm{sg}}$ and with $U_{\mathrm{sl}}$ (Fig. 2), as expected physically. Across sources, however, the rank correlation between $U_{\mathrm{sg}}$ and $e$ is weakly *negative* ($\rho_s = -0.12$), a Simpson’s paradox caused by fluid properties and diameter shifting whole curves, and no single input has $|\rho_s| > 0.38$.

## 3.2 Replicate noise and the accuracy ceiling

Of the 1367 rows, 273 share their eight inputs with at least one other row (61 repeated conditions) but report different $e$ (Fig. 3). No deterministic function of the inputs can return two values for one input, so for any model $f$

$$\frac{1}{N}\sum_{i=1}^{N}(e_i - f(\mathbf{x}_i))^2 \geq \mathrm{MSE}_{\min} = \frac{1}{N}\sum_{g}\sum_{i \in g}(e_i - \bar{e}_g)^2 \tag{4}$$

where $g$ runs over groups of identical inputs and $\bar{e}_g$ is the group mean. For this database $\mathrm{MSE}_{\min} = 0.00115$ (RMSE 0.034), i.e. $R^2 \leq 0.986$ on the full data. Recomputed on random 80% training subsets the ceiling is 0.984–0.988.

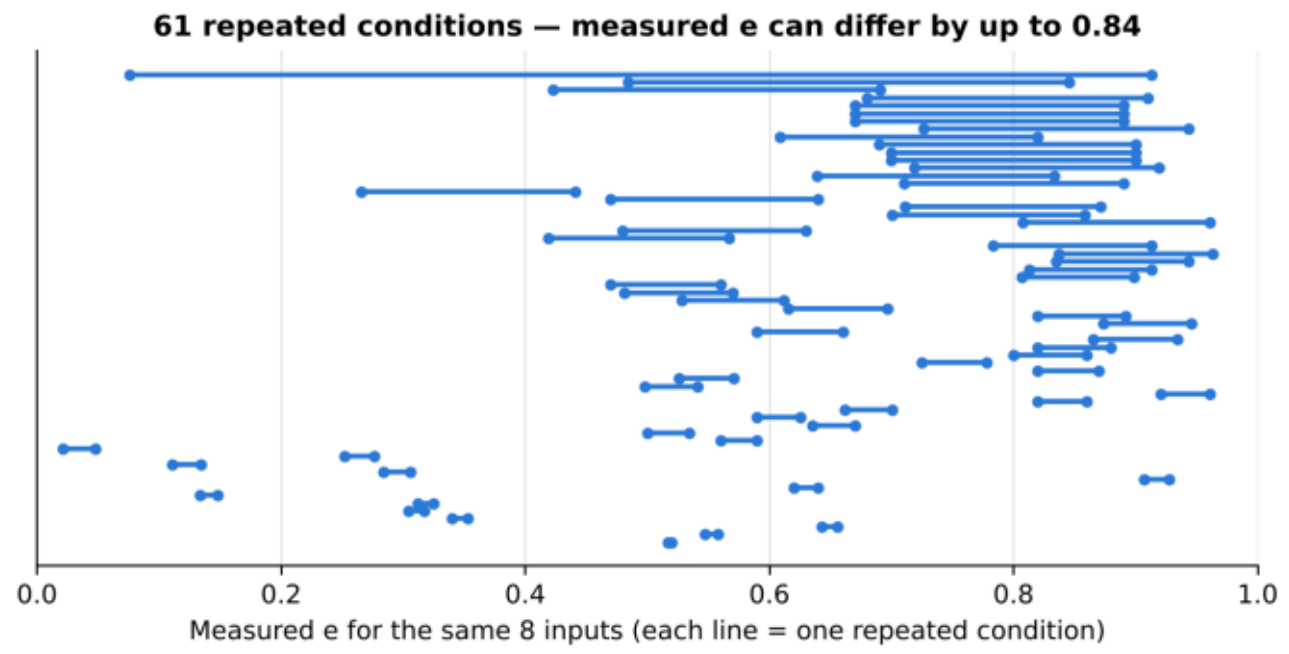

Figure 3. Repeated conditions in the database: each line spans the measured $e$ values reported for identical inputs. The scatter is irreducible and bounds the accuracy of any model.

## 3.3 Models and protocols

**Correlations** were implemented directly from Table 1 and evaluated on all points (they are not trained).

**Paper network.** We re-implemented trainlm in NumPy: analytic Jacobian of Eq. (2), LM steps of Eq. (3) with the paper’s damping schedule, Nguyen–Widrow initialization [25], early stopping on the validation set (20 failures), and return of the best-validation weights. Inputs and targets are scaled to $[-1,1]$ with the min–max mapping of Section 2.2. Because single LM runs are sensitive to initialization, each split uses 10 random restarts and keeps the run with the lowest validation error, a standard MATLAB practice.

**Other regressors.** The five MATLAB Regression Learner methods of the paper’s Table 7 were rebuilt in scikit-learn [26]: linear regression; a coarse decision tree (minimum leaf size 36); a cubic-kernel support-vector machine; a boosted tree ensemble (30 learners, learning rate 0.1); and a Gaussian process (GP) with an isotropic squared-exponential kernel plus noise. Modern additions use $\log_{10}$ of the inputs: random forest [27], extra trees [28], gradient boosting, XGBoost [29], a GP with an automatic-relevance-determination (ARD) kernel, with one length scale per input [30], and a 32-16 tanh network averaged over five random initializations.

**Hyper-parameters and tuning.** No automated hyper-parameter search (grid, random or Bayesian) was performed for any model. The settings in Table 2 were fixed once, from library defaults, the MATLAB presets used by the original paper, or common practice, and the same settings were used under every protocol. The GP kernel hyper-parameters (signal variance, length scales and noise level) are not tuned by hand: they are fitted inside each training fold by maximizing the log marginal likelihood (L-BFGS-B, bounds as listed). Before the final runs we made a small number of exploratory comparisons on the same random folds (raw versus $\log_{10}$ inputs; network size), so the random-CV scores of the modern models may be mildly optimistic; this does not affect the leave-one-source-out conclusions, which were never used to select settings. Because all major model classes deteriorated similarly under LOSO validation, modest hyper-parameter optimization is unlikely to change the central conclusion regarding cross-source generalization.

Table 2. Model settings. All models use scikit-learn 1.x defaults except where listed; “log” denotes $\log_{10}$ inputs followed by standardization where relevant. No hyper-parameter search was performed.

| Model | Settings |
| --- | --- |
| ANN 8-6-1 (paper) | 6 tanh neurons; LM, $\mu_0 = 1$, ×0.8/×1.5; 5000 epochs; 20 validation failures; 10 restarts per split |
| ANN 32-16 | log inputs; tanh; L-BFGS; L2 penalty $\alpha = 10^{-2}$; 5000 iterations; average of 5 seeds |
| GP, ARD | log inputs; constant × RBF (8 length scales, bounds $10^{-3}$–$10^{3}$) + white noise (bounds $10^{-6}$–1); normalized target; marginal-likelihood fit |
| GP, isotropic | standardized raw inputs; as above with one length scale |
| Extra trees / random forest | log inputs; 500 trees; other settings default |
| Gradient boosting | log inputs; 600 trees; learning rate 0.03; depth 5; subsample 0.8 |
| XGBoost | log inputs; 600 trees; learning rate 0.03; depth 6; subsample 0.8; column sample 0.9 |
| Paper presets | coarse tree: min. leaf 36; cubic SVR: $C = 1$, $\epsilon = 0.02$; boosted ensemble: 30 trees, learning rate 0.1, min. leaf 8 |

**Protocols.** (i) *Paper protocol*: ten random 80/10/10 splits. (ii) *Random 5-fold cross-validation*, matching the Regression Learner default. (iii) *Leave-one-source-out* (LOSO): each of the 28 sources is held out in turn and predicted by a model trained on the others, the relevant test when a model is applied to a new facility [17], [22]. We report $R^2$, RMSE, MAE and the share of predictions within ±0.10 of the measurement.

**Software.** All code is in a shared module and four notebooks (exploratory analysis, correlations, ANN reproduction, ML comparison). Seeds are fixed, so re-running the notebooks reproduces every number in this paper; total run time is about 20 minutes on a laptop-class CPU.

# 4 Results

## 4.1 Correlations

All five correlations scatter widely (Fig. 4, Table 3). The best, Cioncolini & Thome (2012), explains only 6% of the variance; three have $R^2 < -0.1$, i.e. they are worse than predicting the mean for every point. The errors are systematic by fluid: Berna (2015) and Aliyu (2017) under-predict steam–water and refrigerant data by 0.3–0.6, whereas Ishii–Mishima over-predicts steam–water by about 0.24. Implementation details matter: omitting Ishii–Mishima’s $(\Delta\rho/\rho_G)^{1/3}$ factor changes its $R^2$ from −0.17 to −1.00, and using the gas density instead of the core density in Cioncolini–Thome (2012) changes its $R^2$ from 0.06 to −0.08.

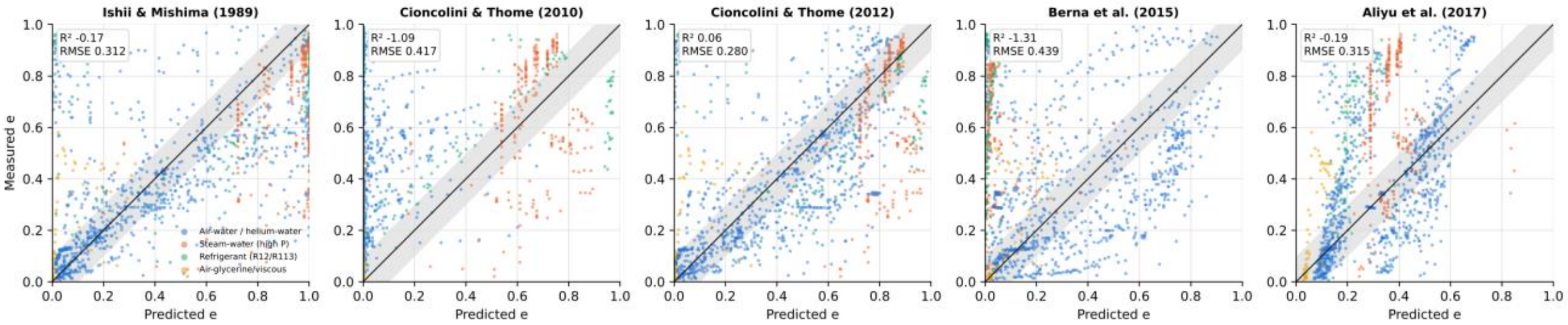

Figure 4. Measured versus predicted $e$ for the five correlations on all 1367 points (grey band: ±0.10). Colors denote fluid systems. Reproduces Fig. 6 f–g of Aliyu et al.

Table 3. Correlations on the full database.

| Correlation | $R^2$ | RMSE | MAE | Bias | within ±0.10 |
| --- | ---: | ---: | ---: | ---: | ---: |
| Cioncolini & Thome (2012) | 0.061 | 0.280 | 0.184 | +0.006 | 50% |
| Ishii & Mishima (1989) | −0.170 | 0.312 | 0.211 | +0.019 | 45% |
| Aliyu et al. (2017) | −0.191 | 0.315 | 0.231 | −0.152 | 39% |
| Cioncolini & Thome (2010) | −1.086 | 0.417 | 0.328 | −0.277 | 17% |
| Berna et al. (2015) | −1.310 | 0.439 | 0.338 | −0.211 | 24% |

## 4.2 The published weights

Table 5 of the original paper lists all 61 weights and biases. Applying them requires the scaling constants $x_{\min}, x_{\max}$ of the input mapping (Section 2.2), which are not reported. With the database extremes (the natural mapminmax choice) and the input order of the paper’s Fig. 2, the network gives $R^2 = -1021$, with outputs down to −13.6. Searching all $8! = 40\,320$ input orderings and two output conventions (raw output, or output mapped back from $[-1,1]$) gives at best $R^2 = -11.7$. **The published network could not be reconstructed using the information available in the article, because the feature-scaling parameters were not reported.** This is a reporting gap rather than evidence about the quality of the original model.

## 4.3 Retraining the 8-6-1 network

With the paper’s settings, one split gives test $R^2 = 0.888$ (RMSE 0.094) and all-data $R^2 = 0.886$. Over ten splits the test $R^2$ is $0.878 \pm 0.045$ (range 0.77–0.92) and the test RMSE about 0.099 (Fig. 6). The neuron study (Fig. 5) confirms that six hidden neurons is a reasonable choice: test $R^2$ climbs from 0.46 with one neuron to 0.88 with six, and six to eight neurons are within the split-to-split scatter. A 3-4-1 network on $\mathrm{Re}_L$, $\mathrm{Re}_G$ and $\mathrm{We}_G$ reaches only $R^2 = 0.45$, confirming the paper’s finding (0.74) that dimensional inputs carry information that these three groups lose.

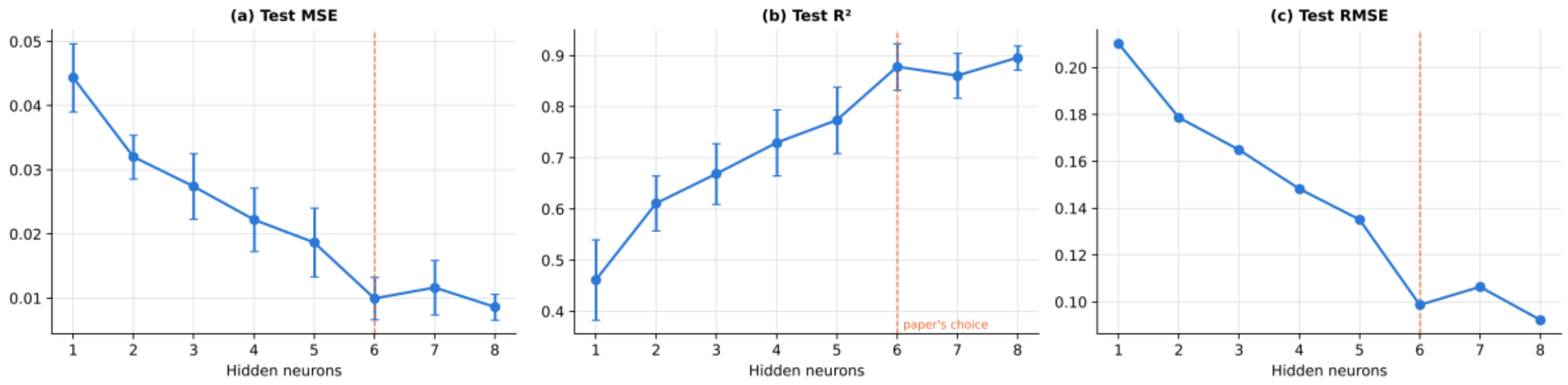

Figure 5. Effect of the number of hidden neurons on the test MSE, $R^2$ and RMSE of the retrained network (mean ± s.d. over 10 splits; dashed line: the paper’s choice). Reproduces Fig. 4 of Aliyu et al.

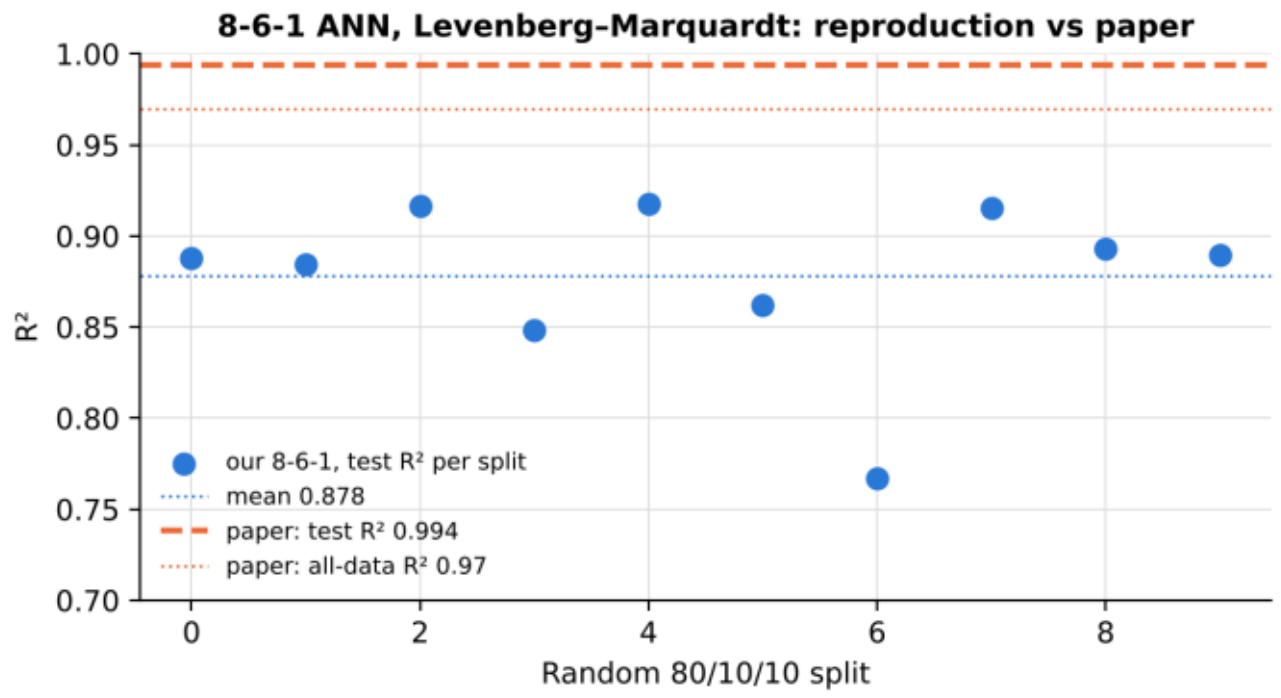

Figure 6. Test $R^2$ of the retrained 8-6-1 network on ten random 80/10/10 splits, compared with the values reported by Aliyu et al.

Two observations may help explain the difference. First, the reported training $R^2$ of 0.9998 lies above the replicate-noise ceiling that we estimate for the public database (Section 3.2), which may indicate that the reported metric was computed on a different basis, scaling convention, subset or preprocessing pipeline than could be reconstructed from the publicly available information. Second, the reported RMSE (0.005) and MSE (0.0019) may refer to different quantities, since $\sqrt{0.0019} = 0.044$; the reported MSE lies between our noise floor (0.0012) and our retrained value ($\approx 0.0095$). We could not determine from the article which basis was used, and we note these points only to make the comparison transparent.

For sensitivity, the paper removed each input in turn and found $U_{\mathrm{sg}}$ most influential, then $U_{\mathrm{sl}}$ and $\rho_G$, with $\mu_G$ least. Repeating this with retrained 7-6-1 networks (Fig. 7), we find $D$ first, then $U_{\mathrm{sg}}$, $\mu_L$ and $\rho_G$, with $\sigma$ and $\mu_G$ least important. We agree that $U_{\mathrm{sg}}$ is among the top two and $\mu_G$ is least important; $D$ probably ranks higher here because it also identifies the experimental source.

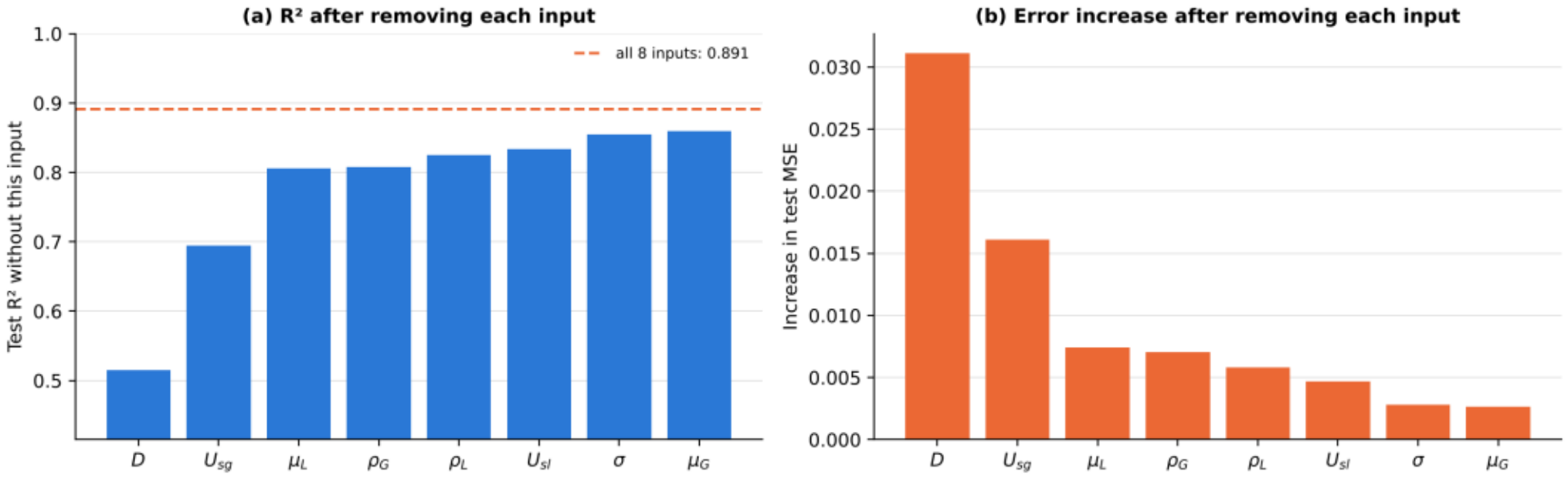

Figure 7. Sensitivity analysis: test $R^2$ after removing each input and retraining a 7-6-1 network (left), and the corresponding increase in test MSE (right), averaged over five splits. Reproduces Fig. 11 of Aliyu et al.

## 4.4 Model comparison under the paper’s protocol

Table 4 compares all models with random 5-fold cross-validation. Two simple models match the paper’s Table 7 almost exactly (linear regression $R^2 = 0.27$ vs 0.26; coarse tree 0.66 vs 0.67), indicating that our data and protocol are equivalent to the original. Boosting (0.75 vs 0.82), the cubic SVM (0.44 vs 0.28) and the isotropic GP (0.89 vs 0.80) are in the same range. The 8-6-1 network reaches 0.84 in this protocol, not 0.97.

Table 4. Random 5-fold cross-validation (out-of-fold predictions for all 1367 points) and leave-one-source-out (LOSO) validation. Paper values from Aliyu et al. [11], Table 7. The isotropic GP was not run under LOSO.

| Model | Paper $R^2$ | $R^2$ | RMSE | within ±0.10 | LOSO RMSE |
| --- | ---: | ---: | ---: | ---: | ---: |
| GP, ARD kernel (log inputs) | — | **0.956** | **0.060** | 93% | 0.278 |
| ANN 32-16, log inputs, 5-seed average | — | **0.956** | 0.061 | 93% | 0.376 |
| Extra trees (log inputs) | — | 0.953 | 0.062 | 92% | 0.270 |
| XGBoost (log inputs) | — | 0.948 | 0.066 | 91% | 0.296 |
| Gradient boosting (log inputs) | — | 0.948 | 0.066 | 91% | 0.295 |
| Random forest (log inputs) | — | 0.941 | 0.070 | 89% | 0.286 |
| GP, isotropic (paper preset) | 0.80 | 0.891 | 0.095 | 82% | — |
| ANN 8-6-1, LM (paper) | 0.97 | 0.837 | 0.117 | 72% | 0.324 |
| Boosted ensemble (paper preset) | 0.82 | 0.746 | 0.145 | 52% | 0.306 |
| Coarse decision tree | 0.67 | 0.659 | 0.169 | 53% | 0.313 |
| SVM, cubic kernel | 0.28 | 0.435 | 0.217 | 61% | 0.321 |
| Linear regression | 0.26 | 0.274 | 0.246 | 26% | 0.321 |
| Best correlation (Cioncolini & Thome 2012) | — | 0.061 | 0.280 | 50% | 0.280 |

The best models, a GP with ARD kernel and a seed-averaged 32-16 network on log inputs, reach RMSE 0.060 ($R^2 = 0.956$), followed closely by extra trees (Fig. 8). This is about half the error of the paper’s architecture and $4.7 \times$ lower than the best correlation; on a fixed 80/20 hold-out (274 points) the 32-16 network gives $R^2 = 0.952$, RMSE 0.062. The gain comes from two easy changes: log-scaling inputs that span up to three decades, and enough capacity combined with averaging over several initializations to suppress the variance of individual networks.

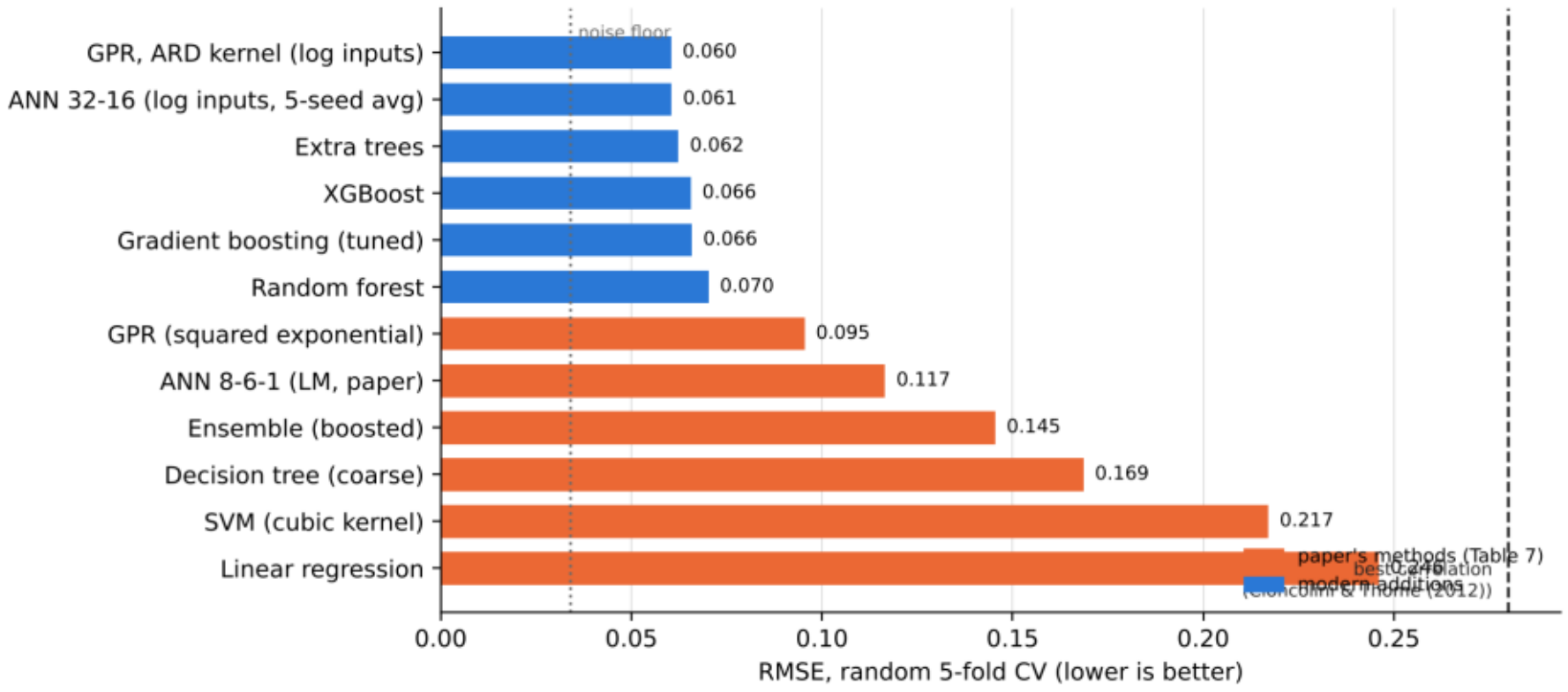

Figure 8. Random 5-fold cross-validated RMSE of all models (orange: methods of the paper’s Table 7; blue: modern additions). Dashed: best correlation; dotted: replicate-noise floor.

## 4.5 Generalization to unseen experimental sources

Random folds place points of the same experiment, often neighboring points on the same curve, in both training and test sets. Under LOSO every ML model degrades to RMSE 0.27–0.38 (Fig. 1, Table 4), the same level as the best correlation (0.28). The most flexible model, the 32-16 network, is the *worst* under LOSO (0.376), whereas extra trees, whose predictions cannot leave the range of the training targets, degrade least (0.270) and beat the correlation in 16 of the 28 sources; the 8-6-1 network does so in 12. Holding out three air–water sources (19, 50.8 and 125 mm) as a “blind” test gives $R^2 = -2.4$ for the 8-6-1 network, against 0.70 reported for the paper’s external blind set (52 points not included in the public data). The two test sets are not equivalent, so this comparison is illustrative rather than direct.

We tested three strategies proposed in recent work to improve extrapolation (Table 5): learning the residual of the best correlation [13], [14], adding the correlation prediction as an input, and monotonic constraints on $U_{\text{sg}}$, $U_{\text{sl}}$ and $\rho_G$ in gradient boosting. None reduced the LOSO error materially; residual learning and monotonic constraints made it slightly worse. The ARD Gaussian process reaches a similar LOSO error (RMSE 0.278), but with one important difference: its 95% predictive intervals ($\pm 1.96\sigma$) contain 94.9% of the held-out measurements, because they widen strongly on unseen sources (Section 4.6).

Table 5. Strategies to improve generalization, tested with extra trees or XGBoost on $\log_{10}$ inputs (5-fold CV and LOSO RMSE).

| Strategy | RMSE, random CV | RMSE, LOSO |
| --- | ---: | ---: |
| Extra trees (reference) | 0.062 | 0.270 |
| Extra trees on the residual $e - e_{\text{CT2012}}$ | 0.065 | 0.290 |
| Extra trees with $e_{\text{CT2012}}$ as an extra input | 0.071 | 0.268 |
| XGBoost, unconstrained | 0.066 | 0.304 |
| XGBoost, monotone in $U_{\text{sg}}, U_{\text{sl}}, \rho_G$ | 0.076 | 0.318 |
| GP, ARD kernel (log inputs) | 0.060 | 0.278 |

## 4.6 Predictive uncertainty of the Gaussian process

Fig. 9 compares the three most relevant predictors on the fixed 80/20 hold-out set (274 points): the ARD GP ($R^2 = 0.952$, RMSE 0.062), the seed-averaged 32-16 network ($R^2 = 0.952$, RMSE 0.062) and the best correlation ($R^2 = -0.06$, RMSE 0.292). The two ML models are practically indistinguishable on points from known sources.

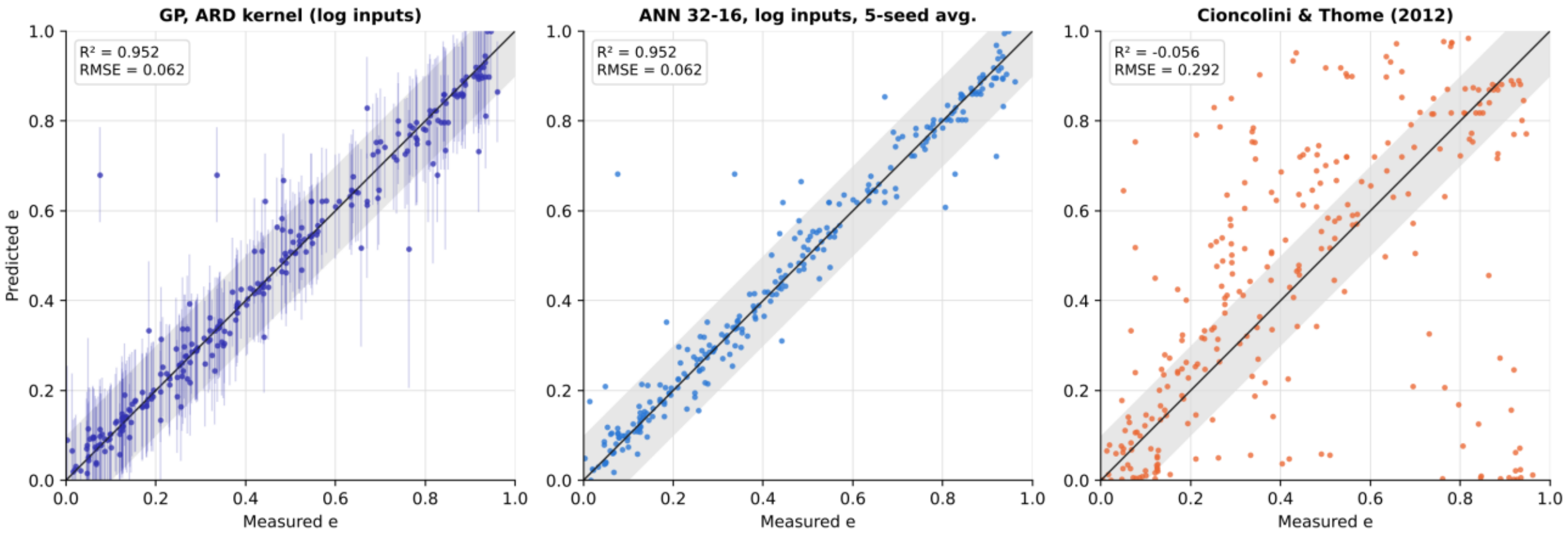

Figure 9. Measured versus predicted $e$ on the 80/20 hold-out set (274 points) for the ARD Gaussian process (with $\pm 1.96\sigma$ intervals), the seed-averaged 32-16 network and the best correlation (grey band: $\pm 0.10$).

Unlike the network, the GP returns a predictive standard deviation $\sigma$ for every point. Fig. 10 tests whether these intervals can be trusted. For a well-calibrated model, a central interval of nominal probability $p$ should contain a fraction $p$ of the measurements, and the standardized residuals $z = (e - \hat{e})/\sigma$ should follow a standard normal distribution. Under random cross-validation the nominal 68%, 90%, and 95% intervals contain 84.9%, 93.2% and 95.1% of the measurements (mean 95% width 0.242). The 95% level is accurate, while the central intervals are conservative: most residuals are much smaller than $\sigma$, and a few are much larger (Fig. 10 b), a heavy-tailed pattern consistent with the repeated-measurement scatter of Section 3.2. Under leave-one-source-out validation the coverages are 58.0%, 87.4% and 94.9%: the central intervals are now somewhat over-confident, because whole sources are shifted up or down (the residual distribution becomes bimodal), but the 95% level is still met. It is met, however, by intervals with a mean width of 0.992, almost the full range of $e$. The GP is therefore not more accurate on unseen sources; what it adds is an honest signal that it is extrapolating, instead of a confident but wrong prediction. Narrower, still-calibrated intervals for new facilities would require either more diverse training data or inputs that describe the facility.

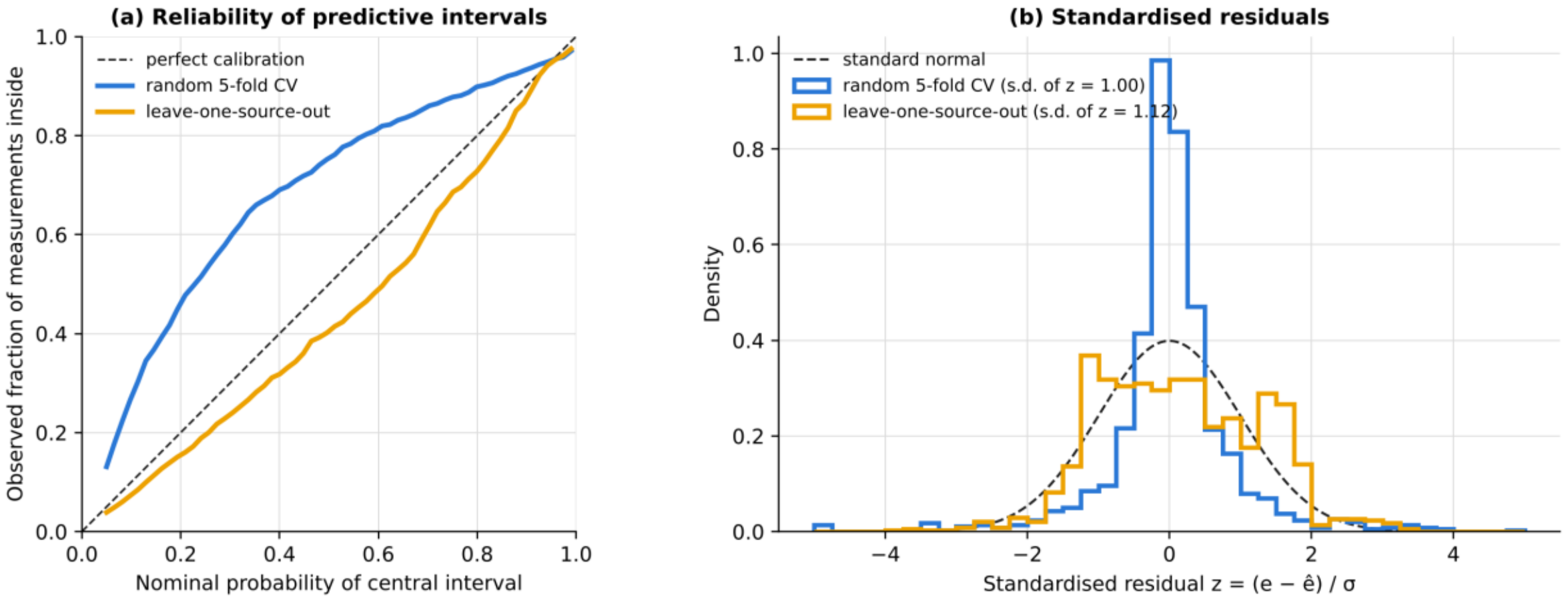

Figure 10. Calibration of the GP predictive uncertainty. (a) Reliability curve: observed fraction of measurements inside the central predictive interval versus its nominal probability (diagonal: perfect calibration). (b) Distribution of standardized residuals $z = (e - \hat{e})/\sigma$ compared with the standard normal density. Blue: random 5-fold CV; yellow: leave-one-source-out.

# 5 Discussion

## 5.1 Why the headline accuracy does not reproduce

The original study’s method is sound and its qualitative conclusions survive: ML beats the correlations by a wide margin, six neurons suffice, and dimensional inputs beat three dimensionless groups. The quantitative gap ($R^2 \approx 0.88$ vs 0.97) has three plausible sources. (i) A single random split is a noisy estimate: across ten splits the test $R^2$ of the same network ranges from 0.77 to 0.92. (ii) Some reported metrics could not be matched to a single computation on the public data, which suggests that they were obtained in scaled units or on a subset. (iii) Without the scaling constants, the published weights cannot be checked independently. None of these is unusual: they are the reporting gaps that recent guidelines aim to close [18], [19].

## 5.2 How to reproduce the study

The following checklist reproduces every number in this paper and can be applied to similar ML closure studies:

1. **Start from the public data** (the paper’s supplementary spreadsheet) and check its ranges against the published tables.
2. **Recover the experimental groups** (here, diameter × fluid) before any modeling.
3. **Compute the replicate-noise floor**, Eq. (4); no reported error should fall below it.
4. **Re-implement the training algorithm faithfully** (here, LM with early stopping and restarts), and report results over many random splits, not one.
5. **Publish the complete model**: weights *and* the input/output scaling constants, the split indices, and code.
6. **Validate by group** (leave-one-source-out) in addition to random splits.

## 5.3 How to improve the ANN

Within the range of known experiments, three changes give the largest gains over the 8-6-1 network: (a) **log-scaled inputs**, which linearize the power-law physics behind every correlation; (b) **more capacity** **with ensembling**: a 32-16 network averaged over five initializations halves the RMSE, consistent with the variance-reduction benefits of deep ensembles [31]; and (c) **non-parametric alternatives**: a GP with one length scale per input matches the best network, trains without restarts and provides a predictive variance whose 95% intervals kept their nominal coverage even on unseen sources (94.9%), albeit by becoming very wide, while extra trees are fast, robust and degrade most gracefully on unseen sources. Each of these is a few lines of scikit-learn.

For new facilities, however, the bottleneck is the data, not the algorithm. The 28 sources differ in fluids, pressure and measurement technique (film withdrawal, film-velocity probes, isokinetic sampling), and these effects are not encoded in the eight inputs. Physics-hybrid strategies [13], [14], [15], [32] did not close the LOSO gap here, which suggests that progress needs (i) more diverse, documented data, ideally with source identifiers, measurement technique and uncertainty, following FAIR principles [33]; (ii) inputs that describe the facility and measurement; and (iii) models that report calibrated uncertainty, so that predictions far from the training data are flagged.

## 5.4 Implications for engineering design

Consider an engineer who uses a trained model to predict $e$ for a new facility, a different pipe, fluid or pressure that is not in the database. Our leave-one-source-out results give the expected accuracy of that use: a typical error (RMSE) of 0.27–0.38 in $e$ for every ML model tested, compared with 0.28 for the best correlation, and per-source errors that can be much larger (in the blind test of Section 4.5, the 8-6-1 network predicts 0.04–0.18 for a 19 mm air–water source measured at $e \approx 0.91$). An error of this size changes the predicted split of liquid between film and core by roughly a quarter of the total liquid flow, which propagates directly into the core density, film thickness and predicted pressure gradient, and into dry-out margins in heated channels. The random-split accuracy reported in most ML studies, including RMSE $\approx 0.06$ here, is therefore not the accuracy a designer should expect in a new application.

Is a correlation then “safer” than a black-box model? On average the two are equally accurate in a new facility, but they fail differently. A correlation is transparent, bounded and monotonic in the expected directions; its errors are systematic by fluid (Section 4.1) and can be anticipated from its calibration range, and it can be audited. A flexible ML model can produce non-physical behavior outside its training data, with no indication that it is doing so. Our recommendations are therefore: (i) use ML models within the envelope of conditions and facilities represented in their training data, where they are clearly superior; (ii) outside that envelope, keep a well-established correlation as the baseline, and use a model with calibrated uncertainty, such as the GP, to detect when a prediction is an extrapolation (very wide intervals); and (iii) whenever a few measurements from the target facility are available, add them to the training data or use them to check the model before relying on it.

## 5.5 Limitations

Source groups were reconstructed from diameter and fluid and may merge or split some original studies; testing the sensitivity of the LOSO results to alternative grouping definitions is left for future work. Our scikit-learn models are close to, but not identical with, MATLAB presets. The paper’s 52-point external blind set is not public, so our “blind” test uses held-out sources instead.

# 6 Conclusions

Random train/test splits of closure databases mix neighboring measurements from the same experimental campaign into training and test sets. The resulting scores therefore describe interpolation within known campaigns, not prediction in a new facility. Using a widely cited ANN study of the entrained droplet fraction in vertical annular flow as a case study, we found that models reaching RMSE ≈ 0.06 under random cross-validation degrade to RMSE 0.27–0.38 when whole sources are held out, no better than the best empirical correlation, and that physics-hybrid residual learning and monotonic constraints do not close this gap. The original study’s qualitative findings hold, while its 8-6-1 network reaches $R^2 \approx 0.88$ rather than 0.97 in our re-implementation, and the published network could not be reconstructed because the scaling parameters were not reported. Within known campaigns, log-scaled inputs with larger seed-averaged networks, or Gaussian processes with ARD kernels, roughly halve the error of the original architecture; the GP additionally provides 95% intervals that keep their nominal coverage on unseen sources, although they become too wide to be useful for design, a signal of extrapolation rather than a substitute for better data. We recommend group-wise validation, noise-floor checks, publication of complete models, and calibrated uncertainty as standard practice for ML closures in multiphase flow.

# 7 Data and code availability

The database is the supplementary file of Aliyu et al. [11]. All code (a shared Python module (efvf.py), four Jupyter notebooks (EDA, correlations, ANN reproduction, ML comparison), the saved best model, result tables and the figures of this paper) is openly available at https://github.com/guillenrondonp/entrained-fraction-reproducibility. Running the notebooks in order regenerates every number and figure.